\documentclass[reprint,superscriptaddress,amsmath,amssymb,aps,physrev]{revtex4-2}
\usepackage{graphicx}   
\usepackage{bm}         
\usepackage{xcolor}     
\usepackage{times}      
\usepackage{dsfont} 
\usepackage[colorlinks=true,allcolors=blue]{hyperref}
\let\vec\boldsymbol

\begin{document}


\title{Spin-wave-driven skyrmions in $d$-wave altermagnets}

\author{Minghao Cong\href{https://orcid.org/0009-0008-5663-560X}{\includegraphics[height=0.75em]{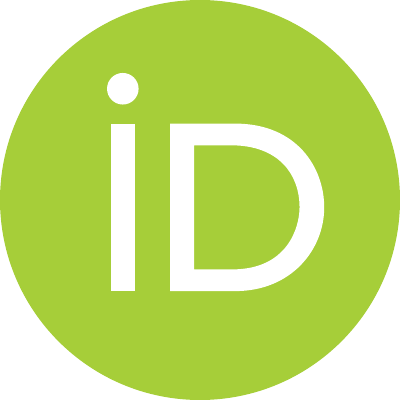}}}
\thanks{These authors contributed equally to this work.}
\affiliation{State Key Laboratory of Spintronics, School of Integrated Circuit Science and Engineering, Beihang University, Beijing 100191, China} 

\author{Nicolai Timon Bechler\href{https://orcid.org/0009-0006-6824-3537}{\includegraphics[height=0.75em]{orcid.pdf}}}
\thanks{These authors contributed equally to this work.}
\affiliation{Institute of Theoretical Solid State Physics, Karlsruhe Institute of Technology, 76131 Karlsruhe, Germany} 

\author{Jilei Chen\href{https://orcid.org/0000-0001-9619-8514}{\includegraphics[height=0.75em]{orcid.pdf}}}
\affiliation{International Quantum Academy, Shenzhen, 518048, China} 

\author{Haiming Yu\href{https://orcid.org/0000-0002-3291-6713}{\includegraphics[height=0.75em]{orcid.pdf}}}
\affiliation{State Key Laboratory of Spintronics, School of Integrated Circuit Science and Engineering, Beihang University, Beijing 100191, China}
\affiliation{International Quantum Academy, Shenzhen, 518048, China} 

\author{Sai Li\href{https://orcid.org/0000-0002-9018-0070}{\includegraphics[height=0.75em]{orcid.pdf}}}
\email{saili@buaa.edu.cn}
\affiliation{State Key Laboratory of Spintronics, School of Integrated Circuit Science and Engineering, Beihang University, Beijing 100191, China} 

\author{Jan Masell\href{https://orcid.org/0000-0002-9951-4452}{\includegraphics[height=0.75em]{orcid.pdf}}}
\email{jan.masell@kit.edu}
\affiliation{Institute of Theoretical Solid State Physics, Karlsruhe Institute of Technology, 76131 Karlsruhe, Germany}

\author{Weisheng Zhao\href{https://orcid.org/0000-0001-8088-0404}{\includegraphics[height=0.75em]{orcid.pdf}}}
\email{wszhao@buaa.edu.cn}
\affiliation{State Key Laboratory of Spintronics, School of Integrated Circuit Science and Engineering, Beihang University, Beijing 100191, China}

\date{\today}

\begin{abstract}
Altermagnets offer a promising platform for spintronics by combining a net compensated magnetization while showing features of net-magnetization magnets in particular crystallographic directions. 
Here, we investigate the dynamics of spin-wave-driven skyrmions in a $d$-wave altermagnet.
We show that the anisotropic magnetic stiffness leads to distinct magnons on the two magnetic sublattices with distinct scattering cross sections and distinct decay lengths.
The resulting imbalance of magnonic linear momentum transfer generates a transverse skyrmion motion, which otherwise cancels in standard antiferromagnets. 
The deflection angle depends linearly on the distance to the magnon source and can reverse sign at a compensation point.
We show that the skyrmion's velocity depends on the direction of the magnon current, with the deflection angle changing sign between perpendicular directions while the compensation point remains unaffected.
Our work provides the quantitative foundation for future low-power spintronic devices based on the positional information of altermagnetic skyrmions.
\end{abstract}
\maketitle

A magnetic skyrmion is a localized spin texture in which the magnetization at the core points opposite to that far from the skyrmion. 
Across the texture, the magnetization direction covers the unit sphere once, giving the skyrmion a topological winding number of magnitude one. 
Skyrmions were first identified in chiral magnets~\cite{muhlbauer2009a,yu2010}, and their mobility under electric currents has motivated proposals to use them as information carriers in magnetic tracks~\cite{fert2013,woo2016}. 
The winding has a direct consequence for a moving skyrmion: 
In a ferromagnet, it gives rise to a gyrotropic force perpendicular to the skyrmion velocity~\cite{iwasaki2013,lin2013,masell2021}.
The resulting deflection, known as the skyrmion Hall effect (SHE), has been observed directly by tracking individual skyrmions~\cite{peng2021}.
In a collinear antiferromagnet, the two sublattice textures carry opposite winding numbers, and their gyrotropic forces cancel~\cite{barker2016b}.
Such motion with compensated SHE is desirable for application as otherwise the skyrmion drifts toward the edge of the material and annihilates. 
The search for controllable platforms has so far revealed a suppressed SHE in ferrimagnets due to angular momentum compensation~\cite{hirata2019}, and antiferromagnetic coupling between magnetic layers has made it possible to stabilize and track rapidly moving compensated skyrmions~\cite{legrand2020,pham2024,bhukta2026}.
However, electric currents dissipate large amounts of energy via Joule heating, so that alternative ways of driving a skyrmion are desirable. 

\begin{figure}[b]
    \centering
	\includegraphics[width=\columnwidth]{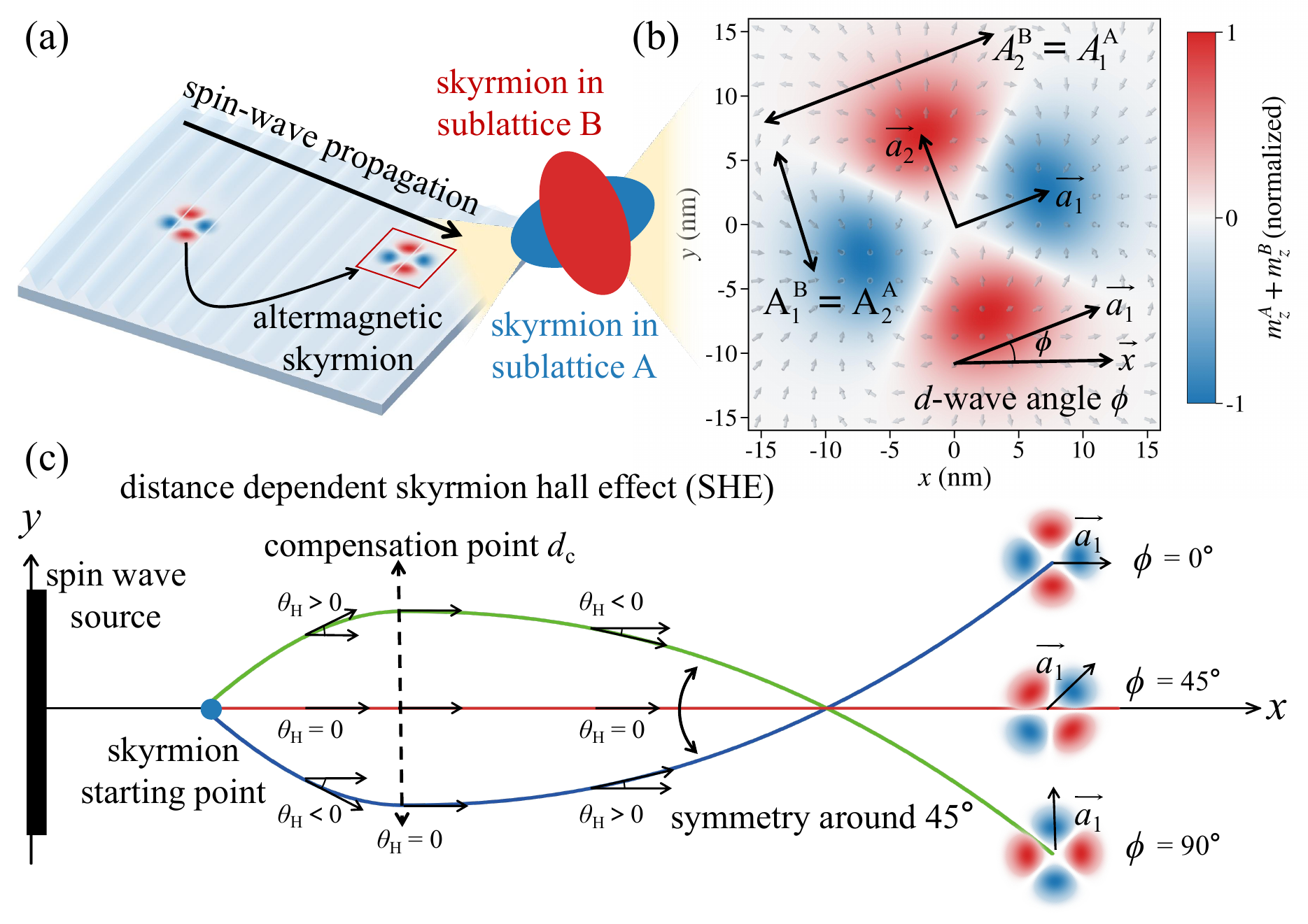}
	\caption{
    Spin-wave drive of a $d$-wave altermagnetic skyrmion. 
    (a) A line source launches spin waves towards the two exchange-locked sublattice textures. 
    (b) Their perpendicular long axes produce a spatial modulation of $m_z^{\rm A}+m_z^{\rm B}$. The crystal axis $\vec{a}_1$ makes an angle $\phi$ with the magnon propagation direction $\hat{e}_x$.
    The exchange along $\vec{a}_1$ is given by $A^i_1 = A + s^i\delta\!A/2$, and along $\vec{a}_2$ by $A^i_2 = A - s^i\delta\!A/2$.
    (c) Sketch of skyrmion trajectories for various crystal orientations (angles $\phi$) as obtained from micromagnetic simulations.
    At the compensation point $d_{\rm c}$, the transverse forces cancel independently of $\phi$.
    }
    \label{fig1}
\end{figure}

A magnon current offers a different way to set a magnetic quasiparticle into motion without Joule heating. 
A spin wave scattered by a skyrmion transfers momentum to the texture, so even an insulating magnet can support skyrmion motion driven by a temperature gradient or a propagating spin wave~\cite{kong2013,nagaosa2014,schuette2014,yanzhou2017}.
In ferromagnets, the skyrmion then moves toward the magnon source with a finite SHE.
Both the magnon population and the angular momentum of the incident wave can affect the motion~\cite{psaroudaki2018,jiang2020}. 
For a bipartite antiferromagnet the polarization of the source is particularly important. 
The two circular polarizations transfer opposite transverse momenta to the skyrmion. 
A circularly polarized source can thus select the sign of the Hall angle, while the two contributions cancel for a linearly polarized source~\cite{daniels2019,lau2024spinwave}. 
The cancellation requires the two polarizations to reach the skyrmion with equal weights, resulting in the motion of the skyrmion away from the magnon source with vanishing SHE.

In an altermagnet, the net magnetization is compensated as in antiferromagnets, but the two sublattices are related by a crystal rotation.
Anisotropic exchange can then spin-split the electronic bands of this collinear, compensated state even without spin–orbit coupling~\cite{hayami2019,smejkal2022,smejkal2022b,tjungwirth2024,jungwirth2026a}. 
The crystal rotation symmetry is also inherited by spin textures: 
In a $d$-wave altermagnet, the skyrmion textures on the two sublattices are elongated along perpendicular axes.
This leads to a distinct quadrupolar texture in the magnetization, see Fig.~\ref{fig1}(b). 
The consequences for current-driven motion have been studied in connection with an anisotropic skyrmion Hall angle~\cite{pengyan2024,dou2026,bechler2026,*bechler2026b}, spin-transfer torques~\cite{vakili2025}, nonlinear motion~\cite{pengyan2026}, and pinning~\cite{souza2026}. 
For a magnon drive, the crystal rotation also acts on the carriers of momentum. 
Magnons of opposite handedness can have different frequencies at the same wavevector~\cite{smejkal2023,liu2024,liu2026c}, and their splitting depends on the propagation directions~\cite{chen2025d,sears2026}. 
Indeed, handedness-dependent scattering of incoherent thermal magnons has been shown to deflect an altermagnetic skyrmion moving under an anisotropy gradient~\cite{liu2026thermal}.

Here, we consider a linearly-polarized magnon source at a fixed frequency and ask whether such a $d$-wave altermagnetic skyrmion shows a finite SHE and how it moves relative to the source, see Fig.~\ref{fig1}(a).
Along a principal crystal axis, the two excited magnon branches propagate with different group velocities. 
Even for equal Gilbert damping, their relative intensities therefore change with distance. 
Combining micromagnetic simulations with a theoretical calculation of the momentum transferred by each branch, we find a distance at which their transverse forces cancel, see Fig.~\ref{fig1}(c). 
The skyrmion continues to move forward through this point while its transverse velocity changes sign. 
To leading order, the exchange anisotropy controls the slope of the Hall angle as a function of distance, but drops out of the compensation distance itself.

\textit{Altermagnetic model.---}
We consider a film of thickness $t_{\rm f}$ with normalized magnetizations $\bm m^i(\bm r)$ on the two sublattices $i=\rm A,\rm B$. 
For textures smooth on the lattice scale and uniform through the thickness, the micromagnetic energy is~\cite{moreels2026}
\begin{align}
     E 
     &= 
     t_{\rm f} \int \mathrm d^2r\,
     \Big[-J\bm m^{\rm A}\!\cdot\bm m^{\rm B}+\sum_{i=\rm A,\rm B} w^i\Big] \, \,,
     \label{eq:energy}
     \\
     w^i 
     &= 
     A^i_{\mu\nu}\,\partial_\mu\bm m^i\cdot\partial_\nu\bm m^i-K(m_z^i)^2
     \nonumber
     \\
     &\quad 
     + D\big[m_z^i\nabla\cdot\bm m^i-(\bm m^i\cdot\nabla)m_z^i\big]
     \,\,.
     \label{eq:density}
\end{align}
Here $J<0$ is the homogeneous antiferromagnetic exchange energy density, the uniaxial anisotropy $K>0$ favors the film normal, and $D$ is the interfacial Dzyaloshinskii-Moriya coupling.
Repeated spatial indices $\mu,\nu$ run over $x,y$. 
The $d$-wave symmetry enters through the stiffness tensor
\begin{equation}
     A^i(\phi)
     = 
     A \mathds{1} 
     +
     s^i \frac{\delta\!A}{2}
     \begin{pmatrix}
         \cos(2\phi) &  \sin(2\phi)
         \\
         \sin(2\phi) & -\cos(2\phi)
     \end{pmatrix}
     \,\, ,
     \label{eq:stiffness}
\end{equation}
with the isotropic stiffness $A$, the anisotropic stiffness $\delta\!A$ and the $d$-wave angle (or crystal rotation angle) $\phi$.
Here, $s^{\rm A}=+1$ and $s^{\rm B}=-1$. 
At $\phi=0$, sublattice A has stiffness $A+\delta\!A/2$ along $\hat{e}_x$ and $A-\delta\!A/2$ along $\hat{e}_y$. 
Rotating the crystal by $90^\circ$ interchanges these values, giving the tensor of sublattice B, see Fig.~\ref{fig1}(b). 
We choose parameters for which an isolated N\'eel skyrmion is stable in the collinear background. 
For its dynamics and for the propagation of spin waves, we use the same Landau-Lifshitz-Gilbert equations on both sublattices,
\begin{equation}
     \partial_{\rm t}{\bm m}^i
     =
     -\gamma\bm m^i\times\bm B^i_{\rm eff}
     +\alpha\bm m^i\times\partial_{\rm t}{\bm m}^i
     \,\,,
     \label{eq:llg}
\end{equation}
where $\bm B^i_{\rm eff}=-(M_{\rm s} t_{\rm f})^{-1}\delta E/\delta\bm m^i(\bm r)$ for the two-dimensional functional in Eq.~\eqref{eq:energy}. 
The saturation magnetization $M_{\rm s}$, gyromagnetic ratio $\gamma>0$, and Gilbert damping $\alpha$ are equal on the two sublattices.

\textit{Spin-wave propagation.---}
\begin{figure}[t]
    \centering
	\includegraphics[width=0.5\textwidth]{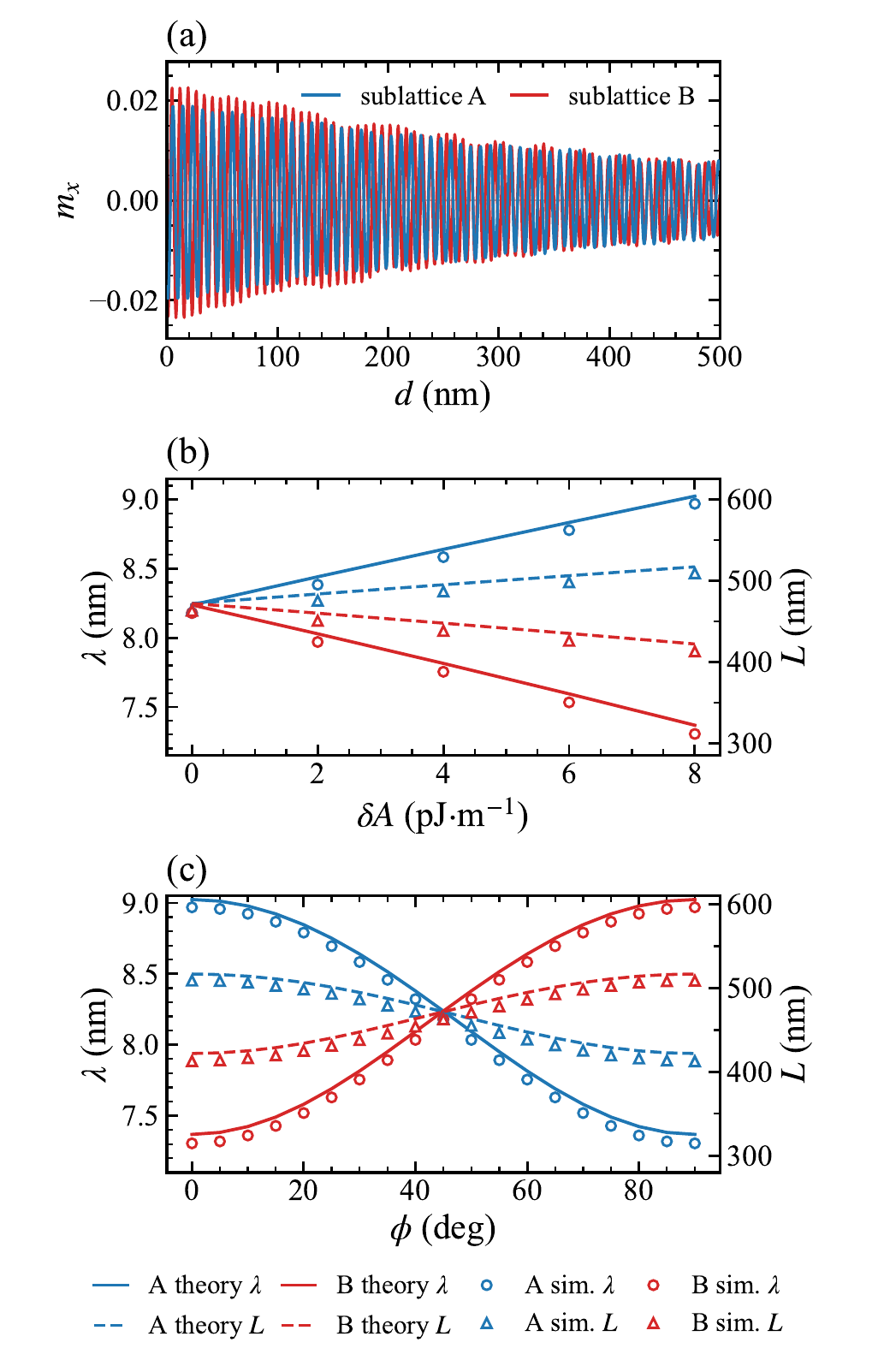}
	\caption{
    (a) Spin waves in the two sublattices at $\phi=0$ and $\delta\!A=8\,\mathrm{pJ\,m^{-1}}$. 
    (b), (c) Wavelength $\lambda^i=2\pi/k^i$ (circles, left axis) and amplitude decay length $L^i$ (triangles, right axis) (b) as a function of $\delta A$ at $\phi=0$ and (c) as a function of $\phi$ at $\delta\!A=8\,\mathrm{pJ\,m^{-1}}$.
    Lines show the linear spin-wave theory, Eq.(3) in the Supplemental Material~\cite{SupplementalMaterial}. 
    }
    \label{fig2}
\end{figure}
We excite both modes with a linearly polarized ac magnetic field localized at $x_0$. 
At large wavevector, each mode resides predominantly on one sublattice, we therefore label them $k^{\rm A/\rm B}$.
Linearizing the Landau-Lifshitz-Gilbert equations about the collinear state gives, at fixed frequency $\omega$ and to first order in $\delta\!A/A$,
\begin{align}
     k^i 
     &\simeq 
     k_0\left[1-s^i\frac{\delta\!A}{4A}\cos(2\phi)\right]
     \,\,, 
     \label{eq:wave_vector}
     \\
     L^i 
     &\simeq 
     L_0\left[1+s^i\frac{\delta\!A}{4A}\cos(2\phi)\right]
     \,\,. 
     \label{eq:length}
\end{align}
Here $k_0(\omega) = \sqrt{M_{\rm s} \left( \omega - \omega_{\rm g} \right)/\left( 2A\gamma \right)}$ is the wave number with the gap $\omega_{\rm g} = \gamma(2K-J)/M_{\rm s}$.
$L_0=v_{\rm g}/(\alpha\omega)$ is the amplitude decay length with the group velocity $v_{\rm g}(\omega) = \partial\omega/\partial k\,|_{k_0} = 4A\gamma k_0 /M_{\rm s}$, both at $\delta\!A=0$. 
Along its stiffer axis, a mode has a longer wavelength and a larger group velocity. 
For the same damping, it therefore also propagates farther.

Figure~\ref{fig2}(a) shows the two waves as obtained from micromagnetic simulations using mumax$^+$~\cite{moreels2026,moreels2026_2}. 
Starting from the source, the oscillations fall out of phase and their envelopes decay at different rates. 
We extract $k^i$ and $L^i$ from the complex transverse magnetization in a strip without a skyrmion.
At $\phi=0$ the splitting grows linearly with $\delta\!A$. 
Rotating the crystal interchanges the two branches, with equal wavelengths and decay lengths at $\phi=45^\circ$, see Figs.~\ref{fig2}(b) and (c). 
The incident amplitudes $\delta^i$ follow the same angular dependence as $k^i$ and $L^i$, $\delta^i=\delta_0+s^i\delta_1\delta\!A\cos(2\phi)$.
Simulation parameters, amplitude fits, and the calculation of the magnon force are given in the Supplemental Material~\cite{SupplementalMaterial}.

\textit{Momentum transfer to the skyrmion.---}
Let $d=x-x_0$ be the distance from the source to the skyrmion.
After an initial acceleration period, the two sublattice textures move with a common velocity.
Their mutual forces and gyrotropic terms cancel in the sum of their Thiele equations~\cite{masell2021,bechler2026}. 
The skyrmion velocity $\vec{v}$ is then parallel to the total magnon force
\begin{equation}
    \vec{v} = \frac{1}{2\alpha\mathcal{D}_0} \left( \vec{F}^{\rm A} + \vec{F}^{\rm B} \right)
    \, \, .
    \label{eq:thiele}
\end{equation}
The dissipation tensors $\mathcal{D}^i_{\mu \nu} = \int \left[ \left( \partial_{\mu} \vec{m}^i \right) \cdot \left( \partial_{\nu} \vec{m}^i \right) \right] d^2 r$ are related by a $90^\circ$ rotation, so their sum is isotropic.
We therefore introduce $\mathcal{D}_{0} = (\mathcal{D}^\mathrm{A}_{xx} + \mathcal{D}^\mathrm{A}_{yy})/2 = (\mathcal{D}^\mathrm{B}_{xx} + \mathcal{D}^\mathrm{B}_{yy})/2$.
Using $2 A\,k_0^2(\omega) \gamma/M_\mathrm{s} = (\omega - \omega_g)$, the magnon force is
\begin{equation}
     \vec{F}^{i}
     \simeq
     4 A \frac{\gamma}{M_\mathrm{s}} \, k_0^2(\omega)
     {\delta^i}^2 e^{-2d/L^i}
     \begin{pmatrix}
        \sigma^i_\parallel \\[4pt]
        \sigma^i_\perp
     \end{pmatrix}
     \,\,.
     \label{eq:force}
\end{equation}
The parallel and perpendicular cross sections, $\sigma^i_\parallel$ and $\sigma^i_\perp$, are integrals of the differential cross sections, weighted by the momentum transferred in the directions parallel and perpendicular to the drive.
For isotropic exchange, $\delta\!A = 0$, the two modes transfer equal longitudinal momenta and opposite transverse momenta. 
Equal incident intensities therefore drive the skyrmion along the drive direction, $\hat{e}_x$. 

To isolate the contributions linear in $\delta\!A$ to the scattering cross sections, we compute the cross sections numerically and analyze their symmetries (Supplemental Material~\cite{SupplementalMaterial}).
At $\delta\!A=0$, we write $\sigma^i_\parallel=\sigma_\parallel^0$ and $\sigma^i_\perp=s^i\sigma_\perp^0$. 
To first order in $\delta\!A$, $\sigma^i_\parallel$ and $\sigma^i_\perp$ both acquire direction-dependent factors.
Because of $d$-wave symmetry, two out of these four terms cancel in Eq.~\eqref{eq:thiele}, while the other two add up to $2\,\delta\!A\,\sigma_{\parallel}^{1s}\sin(2\phi)$ and $2\,\delta\!A\,\sigma_{\perp}^{1c}\cos(2\phi)$, which, to first order in $\delta\!A/A$, gives
\begin{align}
     v_x 
     &\simeq 
     v(d)
     \big[\sigma_\parallel^0 + \delta\!A\,\sigma_\parallel^{1s}\sin(2\phi)\big]
     \,\,,
     \label{eq:vx}
     \\
     v_y 
     &\simeq 
     v(d) \, \Lambda(d)\, \sigma_\perp^0 \, \delta\!A \cos(2\phi)
     \,\,,
     \label{eq:vy}
\end{align}
with the distance-dependent prefactors
\begin{align}
     v(d) &= \frac{4 A \gamma k_0^2(\omega)\delta_0^2}{\alpha M_\mathrm{s} \mathcal{D}_0} e^{-2 d/L_0}
     \,\,,
     \\
     \Lambda(d)
     &=
     2 \frac{\delta_1}{\delta_0}
     + \frac{\sigma_\perp^{1c}}{\sigma_\perp^0}
     + \frac{d}{2A L_0}
     \,\,.
     \label{eq:lambda}
\end{align}
The third term in Eq.~\eqref{eq:lambda} stems from the difference between the two sublattice decay lengths, $L^\mathrm{A}$ and $L^\mathrm{B}$.
It gives the transversal velocity a distance dependence beyond the exponential decay.

\begin{figure}[t]
    \centering
	\includegraphics[width=0.5\textwidth]{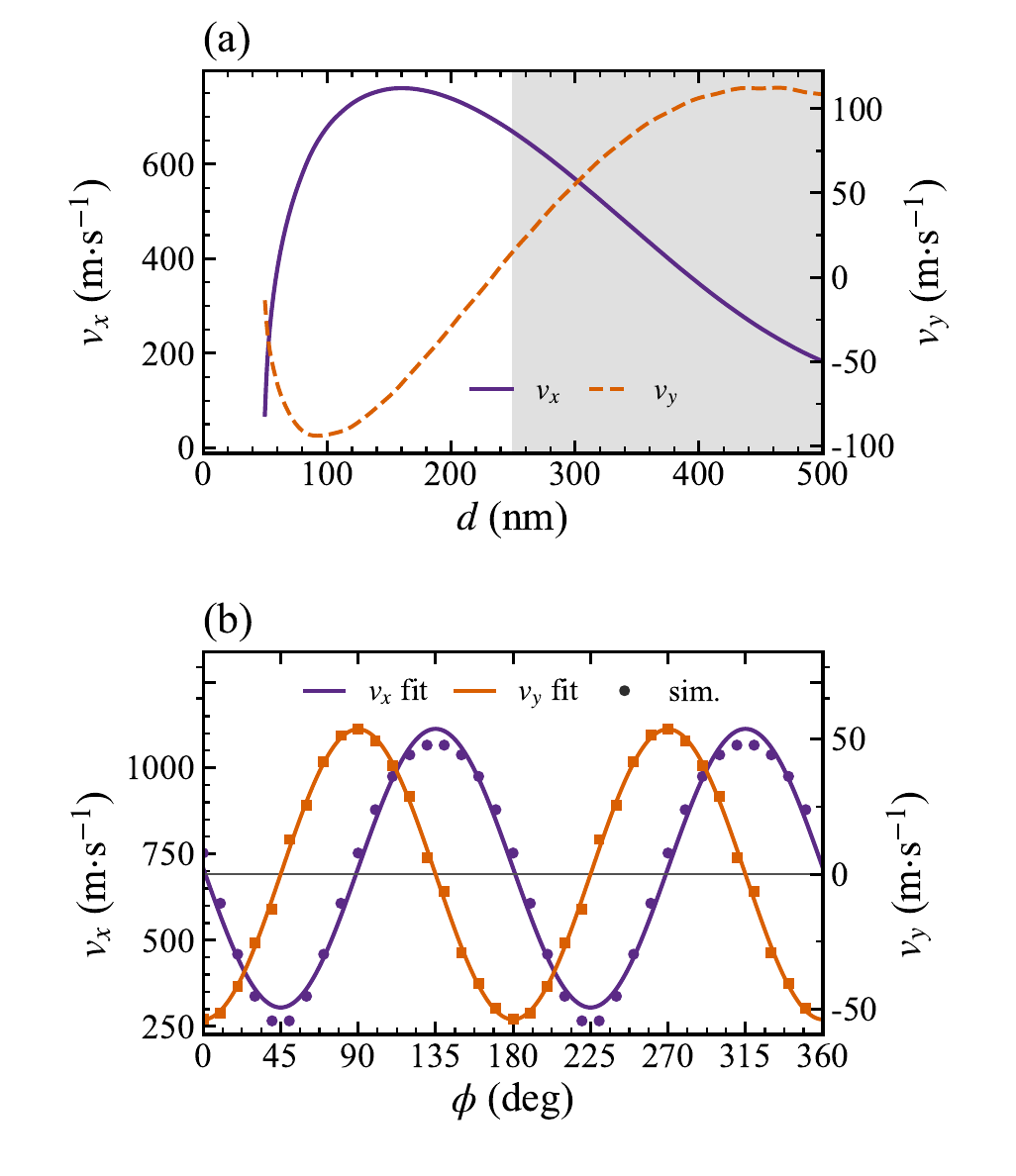}
	\caption{
    (a) Longitudinal and transverse skyrmion velocities along a simulated trajectory (left and right axes, respectively). 
    The shaded interval is used to fit the decay of $v_x$.
    Simulations use $\delta A=8\,\mathrm{pJ\,m^{-1}}$ and $\phi=0^\circ$.
    (b) Velocities upon rotating the crystal (or magnon source) by the angle $\phi$ at $\delta A=8\,\mathrm{pJ\,m^{-1}}$. %
    Symbols are simulation data, obtained by averaging over velocities in the interval $d\in[120\,\rm{nm}, 220\,\rm{nm}]$, and lines are fits to $\sin(2 \phi)$ and $\cos(2\phi)$, respectively.
    }
    \label{fig3}
\end{figure}

Figure~\ref{fig3}(a) follows the skyrmion from rest. 
Initially, it accelerates away from the source and acquires a negative transverse velocity. 
Farther downstream, $v_x$ passes through a maximum and decreases as the incident intensity decays. 
Meanwhile, $v_y$ passes through zero and becomes positive. 
The decay of $v_x$ at large distances can be compared directly with the intensity decay length $L_0/2$ measured in the absence of the skyrmion (Supplemental Material~\cite{SupplementalMaterial}).
Rotating the crystal provides a separate test, see Fig.~\ref{fig3}(b). 
The modulation of $v_x$ about its mean follows $\sin(2\phi)$, whereas $v_y$ follows $\cos(2\phi)$, consistent with our analytical Thiele approach. 

\textit{Hall-angle compensation.---}
The local skyrmion Hall angle $\theta_{\rm H}$ measures the slope of the skyrmion trajectory, $\tan \left( \theta_{\rm H} \right) = \mathrm{d}y/\mathrm{d}x = v_y/v_x$, and is given by
\begin{equation}
    \tan\left(\theta_\mathrm{H} \right) 
    \simeq
    \Lambda(d) \frac{\sigma^0_\perp}{\sigma^0_\parallel} \frac{\delta\!A \cos(2\phi)}{1 + (\sigma^{1s}_\parallel/\sigma^0_\parallel) \, \delta\!A \sin(2\phi)} \, \,.
    \label{eq:Hall_angle}
\end{equation}
For $\delta\!A\cos(2\phi)\ne0$, the transverse motion reverses where $\Lambda(d_{\rm c})=0$, or
\begin{equation}
     d_{\rm c}
     =
     - 2 A L_0 \left(2\frac{\delta_1}{\delta_0}+\frac{\sigma_\perp^{1c}}{\sigma_\perp^0}\right)
     \,\,.
     \label{eq:compensation}
\end{equation}
For dominating $\delta_1$/$\delta_0 < 0$ one obtains a finite compensation point distance $d_{\rm c}>0$.
The compensation point is at this order independent of the anisotropic stiffness $\delta\!A$ and the crystal rotation $\phi$.
Thus, the skyrmion can reverse its transverse velocity while both magnon intensities decrease monotonically.

\begin{figure}[t]
    \centering
	\includegraphics[width=0.5\textwidth]{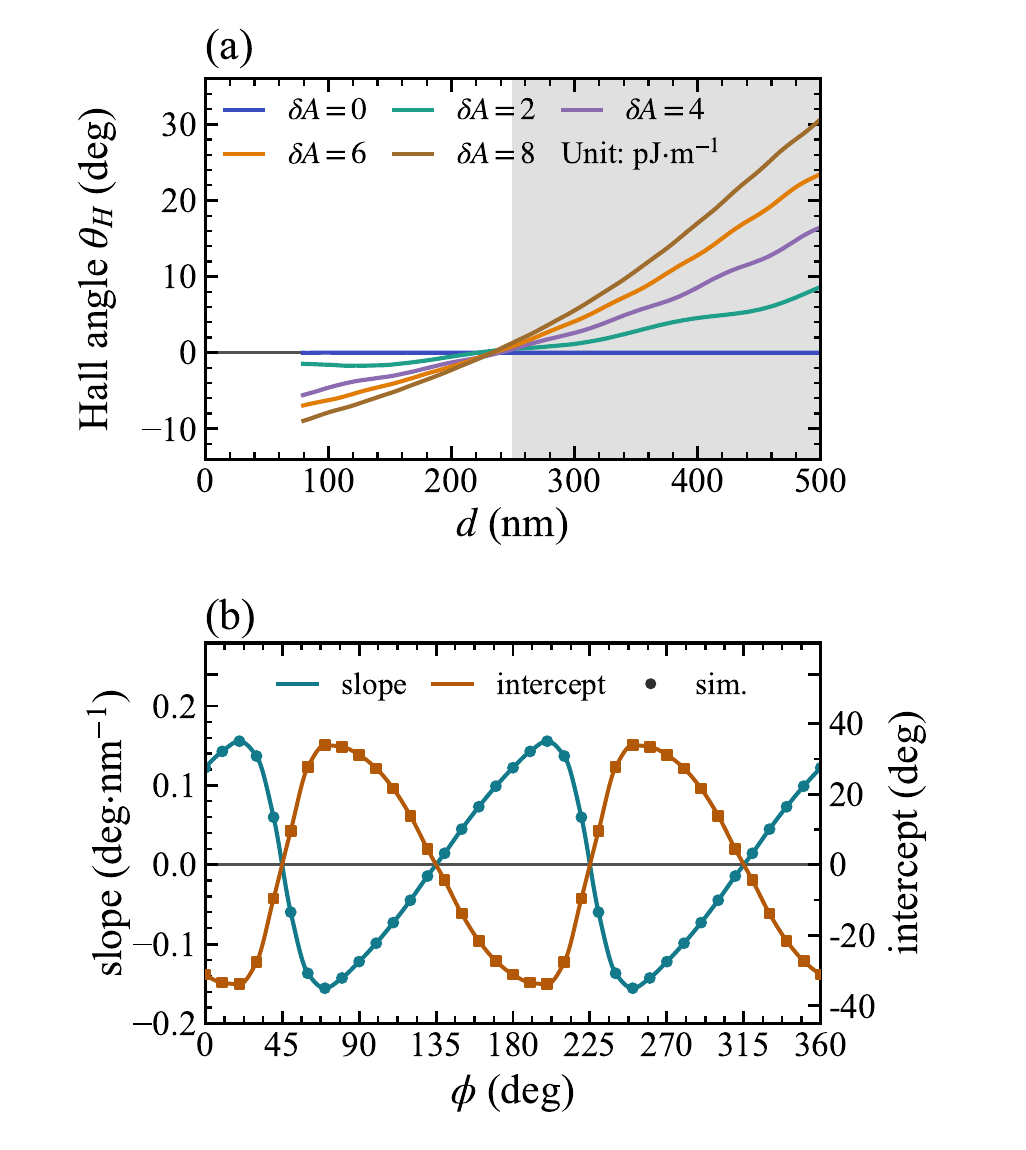}
	\caption{
    (a) Hall angle along the trajectory for $\delta\!A=0$ to $8\,\mathrm{pJ\,m^{-1}}$ at $\phi = 0^\circ$. 
    The curves for finite $\delta\!A$ cross zero near $230\,\mathrm{nm}$.
    (b) Slope (left axis) and intercept (right axis) of linear fits to $\theta_{\rm H}(d)$ in the shaded distance interval, as functions of crystal orientation $\phi$ at $\delta\!A=8\,\mathrm{pJ\,m^{-1}}$.
    The slope shows the expected $\phi$ dependence of $\propto \cos(2\phi)/(1 + q \sin(2 \phi))$ with the dimensionless factor $q$ that depends on details of the model, here $q=(\sigma^{1s}_\parallel/\sigma^0_\parallel) \, \delta\!A$, see Eq.~\eqref{eq:Hall_angle}. %
    The intercept shows the Hall angle $\theta_{\rm H}$ extrapolated to $d = 0$.
    }
    \label{fig4}
\end{figure}

Figure~\ref{fig4}(a) shows the skyrmion Hall angle $\theta_{\rm H}$ for several exchange anisotropies $\delta\!A$. 
Increasing $\delta\!A$ separates the curves on either side of a nearly common zero at $d \approx 230\,\mathrm{nm}$.
For $\delta\!A=0$ the Hall angle vanishes along the entire trajectory.

Strictly to first order, the Hall angle, Eq.~\eqref{eq:Hall_angle}, is proportional to $\delta\!A\cos(2\phi)$.
Beyond first order, the $\sin(2\phi)$ modulation of the longitudinal velocity breaks the symmetry of $\cos(2\phi)$ under a $90^\circ$ rotation combined with a sign change.
This explains why the slope and intercept of the large distance Hall angle linear fit in Fig.~\ref{fig4}(b) retain their $180^\circ$ period yet have unequal magnitudes at orientations separated by $90^\circ$, resulting in a pronounced sawtooth pattern.
Additional distance scans for varying damping and drive frequency are given in the Supplemental Material~\cite{SupplementalMaterial}.

The incident amplitudes $\delta^i$, the scattering cross sections $\sigma^i_\perp$ and $\sigma^i_\parallel$, and the decay length $L^i$ can all be determined independently, either from separate simulations or from our analytical results, so that the Thiele equation predicts the skyrmion velocity without any fitting parameters.
While this description correctly captures the symmetries of the problem, the predicted velocities deviate from the simulated ones by up to about 40\%.
We attribute this discrepancy to the approximations underlying the magnon force calculation and to uncertainties in the extraction of the scattering cross sections.

In summary, a fixed spin-wave source can drive an altermagnetic skyrmion to opposite sides of the propagation direction in succession. 
Scattering sets the transverse momentum transferred by each magnon branch, while their different decay lengths change the relative weight of those transfers along the trajectory.
The compensation point thus marks where two transverse magnon forces cancel, even as their longitudinal components continue to drive the skyrmion forward.
These results pave the way towards controlled steering of skyrmions in compensated magnets with a low-energy driving mechanism free of Joule heating, and for understanding the intricate dynamics of altermagnetic spin waves and quasiparticles that can show either antiferromagnetic, ferromagnetic, or, as shown here, genuinely new and unique characteristics.

\begin{acknowledgments}
M.~C. acknowledges funding from the Beijing Natural Science Foundation under Project QY25207. S.~L. acknowledges funding from the Young Elite Scientists Sponsorship Program of the Beijing High Innovation Plan (20250782) and the National Natural Science Foundation of China under Grant 62404015.
N.~T.~B. and J.~M. acknowledge funding from the Deutsche Forschungsgemeinschaft (DFG, German Research Foundation) under the Emmy-Noether program (Project No.~547968854) and under the Priority Program SPP 2558 (Project No.~581438100).
H. Y. acknowledges the support by the National Key Research and Development Program of China Grants No. 2022YFA1402801, the NSF China under No. 12525406, No. 12474104, and No. 12550004. J. C. acknowledges the NSF China under No. 12674147 and No. 52650003.
This work was supported by the New Cornerstone Science Foundation through the XPLORER PRIZE and the Beijing Outstanding Young Scientist Program.\\
AI tools were used to improve the language of this manuscript.
\end{acknowledgments}

\bibliography{refs}

\end{document}